\documentclass[a4paper,11pt]{article}
\usepackage{pos}
\usepackage{float}
\usepackage{euscript}
\usepackage{fancybox}
\usepackage{enumerate}
\usepackage{widetext}
\usepackage{subfigure}
\usepackage[compat=1.0.0]{tikz-feynman}

\newcommand{\Meu}{\EuScript{M}}

\def\st{\hbox{}} 
\usepackage[figuresright]{rotating}
\usepackage[symbol]{footmisc}
\renewcommand{\thefootnote}{\fnsymbol{footnote}}
\def\rQCED{{\rm QCED}}

\newcommand{\sfac}{\mathfrak{s}}
\title{YFS MC Approach to Precision High Energy Collider Physics with Collinear Enhancement: Current Status}
\ShortTitle{YFS MC Approach to Precision High Energy Collider Physics ...}
\centerline{BU-HEPP-26-04, 11/2026}
\author*[a]{B.F.L. Ward}
\author[b]{S. Jadach\footnote[2]{Deceased.}} 
\author[a]{S. Roy}
\author[b]{Z. A. Was}
\author[c]{S.A. Yost}

\affiliation[a]{Department of Physics, Baylor University,\\
  Waco, TX, USA}

\affiliation[b]{Institute of Nuclear Physics,\\
Krakow, PL}

\affiliation[c]{Department of Physics, The Citadel,\\
  Charleston, SC, USA}

\emailAdd{bfl\_ward@baylor.edu}
\emailAdd{suvadeep\_roy1@baylor.edu}
\emailAdd{zbigniew.was@ifj.edu.pl}
\emailAdd{yosts1@citadel.edu}

\abstract{We present new results using collinearly enhanced YFS IR resummation theory that includes all of the attendant collinear contributions which exponentiate. The new results are realized in the context of the KKMChh MC, where the attendant new resummed contributions have been shown to agree with known results from the collinear factorization approach. We argue that they improve the corresponding precision tag for a given level of exactness in the respective YFS hard radiation residuals. Comparisons with LHC data are illustrated.}

\FullConference{43rd International Conference on High Energy Physics (ICHEP2026)\\
30 July to 5 August , 2026\\
Natal, Brazil\\}

\begin{document}
\maketitle

\section{Introduction}
The planned future accelerators dictate the future of precision theory, where we specifically mention here the following: FCC, CLIC, LCF, CEPC, SPPC, SSC-RESTART?
If we use the FCC as an example, factors of $\sim 5 -100$ are needed in the precision of the attendant theoretical predictions. In this context, various forms of 
resummation in quantum field theory may play significant roles. Here, we feature amplitude-based resummation based on the YFS~\cite{yfs:1961} methodology
with the FCC requirements always in our minds. \par
Specifically, the YFS methodology is exact in the infrared limit but treats collinear logs with partial resummation with a remainder 
that is treated perturbatively in its $\bar{\beta}_n$
residuals. In contrast, DGLAP-based collinear factorization treats the collinear logs to all orders but is non-exact in the infrared limit -- see Ref.~\cite{bertone-2022} and references therein ('All roads lead to Rome.'). A key point in the YFS exact amplitude resummation that we realize on an event-by-event basis by MC methods is that we get enhanced precision for a given level of exactness in the respective residuals: LO, NLO, NNLO, NNNLO, ... . Here, we discuss the elements of the collinear improvement of the YFS methodology as given in Ref.~\cite{Jadach:2023cl1} in the context of the latter enhancement with an eye toward the precision requirements of the FCC.\par
The remainder of our discussion proceeds as follows. We start in the next Section with a brief review of the relevant YFS methodology as it remains not generally familiar. We then turn in Section 3 to an update of its collinear enhancement and the attendant application to precision theory relevant to the needs for the FCC (and HL-LHC) physics program(s). We conclude with some summary remarks in Section 4. \par
\section{Review of YFS Exact Amplitude-Based Resummation}
It is still true that our YFS~\cite{yfs:1961} exact amplitude-based resummation theory, especially its CEEX~\cite{Jadach:2000ir} realization, is generally not familiar in our field. We present in this section a brief recapitulation of the theory accordingly before turning to some new results based on it in the next section.\par
The following master formula exhibits the theory:
{\small
\begin{eqnarray}
&d\bar\sigma_{\rm res} = e^{\rm SUM_{IR}(QCED)}
   \sum_{{n,m}=0}^\infty\frac{1}{n!m!}\int\prod_{j_1=1}^n\frac{d^3k_{j_1}}{k_{j_1}} \cr
&\prod_{j_2=1}^m\frac{d^3{k'}_{j_2}}{{k'}_{j_2}}
\int\frac{d^4y}{(2\pi)^4}e^{iy\cdot(p_1+q_1-p_2-q_2-\sum k_{j_1}-\sum {k'}_{j_2})+
D_\rQCED} \cr
&{\tilde{\bar\beta}_{n,m}(k_1,\ldots,k_n;k'_1,\ldots,k'_m)}\frac{d^3p_2}{p_2^{\,0}}\frac{d^3q_2}{q_2^{\,0}},
\label{subp15b}
\end{eqnarray}}
where the {\em new}\footnote{The {\em non-Abelian} nature of QCD requires a new treatment of the corresponding part of the IR limit~\cite{Gatheral:1983} so that we usually include in ${\rm SUM_{IR}(QCED)}$ only the leading term from the QCD exponent in Ref.~\cite{Gatheral:1983} -- the remainder is included in the residuals $\tilde{\bar\beta}_{n,m}$ .}(YFS-style) residuals   
{$\tilde{\bar\beta}_{n,m}(k_1,\ldots,k_n;k'_1,\ldots,k'_m)$} have {$n$} hard gluons and {$m$} hard photons. The definitions of the new residuals and the  infrared functions ${\rm SUM_{IR}(QCED)}$ and ${ D_\rQCED}$ are given in Ref.~\cite{mcnlo-hwiri,mcnlo-hwiri1}.  For reference, we note that the FCCee precision requirements, with its expectation of $\sim 5 \times 10^{12} Z's,$ will require $\tilde{\bar\beta}_{n,m}$ to be exact in \newline
$${\cal O}\left(\frac{\alpha}{\pi}, \frac{\alpha}{\pi}L, \left(\frac{\alpha}{\pi}\right)^2, \left(\frac{\alpha}{\pi}\right)^2L, \left(\frac{\alpha}{\pi}\right)^2L^2, \left(\frac{\alpha}{\pi}\right)^3L^2, \left(\frac{\alpha}{\pi}\right)^3L^3, \left(\frac{\alpha}{\pi}\right)^4L^4\right)$$ where $L = \ln\frac{s}{m_e^2}$ is the usual big log in an obvious notation. As explained in Ref.~\cite{mcnlo-hwiri,mcnlo-hwiri1}, parton shower/ME matching leads to the replacements {$\tilde{\bar\beta}_{n,m}\rightarrow \hat{\tilde{\bar\beta}}_{n,m}$}, which allow us to connect with  MC@NLO~\cite{mcnlo,mcnlo1}, via the basic formula{\small
\begin{equation}
{d\sigma} =\sum_{i,j}\int dx_1dx_2{F_i(x_1)F_j(x_2)} d\hat\sigma_{\rm res}(x_1x_2s).
\label{bscfrla}
\end{equation}}
\par
New results have been obtained using eq.(\ref{subp15b}) in precision LHC and FCC physics. As an approach to quantum gravity, one of us (BFLW) has extended (See Ref.~\cite{ijmpa2018} and references therein.)  eq.(\ref{subp15b}) to the general theory of relativity and thereby obtained a first principles estimate of the cosmological constant that is close to observation~\cite{ward:2013dkunv}.  In the next Section, we turn to new results that are attendant to the recent collinear improvement of the YFS resummation theory as given in Ref.~\cite{Jadach:2023cl1}.\par
\section{Improving the Collinear Limit of YFS Theory: Update}
Specializing the eq.(\ref{subp15b}) to the prototypical processes $e^+e^-\rightarrow f\bar{f}+n\gamma, \; f = \ell, q, \; \ell=e,\mu,\tau,\nu_e,\nu_\mu,\nu_\tau, \; q = u,d,s,c,b,t$ here we may present as our starting point the basic YFS formula, a specialization of eq.(\ref{subp15b}), for the cross-section under study as 
\begin{equation}
\sigma =\frac{1}{\text{flux}}\sum_{n=0}^{\infty}\int d\text{LIPS}_{n+2}\; \rho_A^{(n)}(\{p\},\{k\}),
\label{eqn-yfsmth-1}
\end{equation}
where $\text{LIPS}_{n+2}$ denotes Lorentz-invariant phase space for $n+2$ particles, $A=\text{CEEX},\;\text{EEX}$, the incoming and outgoing fermion momenta are abbreviated as 
$\{p\}$, and the $n$ photon momenta are denoted by $\{k\}$. We have (See Refs.~\cite{Jadach:2000ir,Jadach:1999vf}.)
\begin{equation}
\rho_{\text{CEEX}}^{(n)}(\{p\},\{k\})=\frac{1}{n!}e^{Y(\Omega;\{p\})}\bar{\Theta}(\Omega)\frac{1}{4}\sum_{\text{helicities}\;{\{\lambda\},\{\mu\}}}
\left|\Meu\left(\st^{\{p\}}_{\{\lambda\}}\st^{\{k\}}_{\{\mu\}}\right)\right|^2.
\label{eqn-yfsmth-2}
\end{equation}
(The corresponding formula for the $A=\text{EEX}$ case is given in Refs.~\cite{Jadach:2000ir,Jadach:1999vf}.) $Y(\Omega;\{p\})$ is the YFS infrared exponent.
The region $\Omega$ specifies the respective infrared integration limits and its characteristic function
$\Theta(\Omega,k)$ for a photon of energy $k$, with $\bar\Theta(\Omega;k)=1-\Theta(\Omega,k)$ and $$\bar\Theta(\Omega)=\prod_{i=1}^{n}\bar\Theta(\Omega,k_i).$$
By definition, $\Theta(\Omega,k)=1$  for $k\in\Omega$ 
and $\Theta(\Omega,k)=0$ for $k\not\in \Omega$.
We note that, for $\Omega$ defined with the condition $k^0<E_{\min},$ the YFS infrared exponent reads
\begin{equation}
  \label{eq:YFS-ffactor}
  \begin{split}
   &Y(\Omega;p_1,...,p_4)
  =   Q_e^2   Y_\Omega(p_1,p_2)  +Q_f^2   Y_\Omega(p_3,p_4)\\
&\qquad\qquad
     +Q_e Q_f Y_\Omega(p_1,p_3)  +Q_e Q_f Y_\Omega(p_2,p_4) 
     -Q_e Q_f Y_\Omega(p_1,p_4)  -Q_e Q_f Y_\Omega(p_2,p_3),
  \end{split}
\end{equation}
where 
\begin{equation}
\label{eq:form-factor}
Y_\Omega(p,q) 
     \equiv  2 \alpha \tilde{B}(\Omega,p,q)   +2 \alpha \Re B(p,q) 
\end{equation}
is a sum of the real infrared contribution determined by the real emission infrared function $\tilde{B}$ and the virtual infrared contribution determined by the virtual infrared function $B$. The CEEX amplitudes ~$\{\Meu\}$ and infrared functions $B$ and $\tilde{B}$ are defined in Refs.~\cite{Jadach:2000ir,Jadach:1999vf,Jadach:2013aha}. \par
The higher precision requirements for HL-LHC/FCC physics motivates improving the collinear limit of YFS theory. In the usual YFS theory the virtual infrared function $B$ in the s-channel resums ~\cite{yfs:1961}  (exponentiates) the non-infrared term
$\frac{1}{2}Q_e^2{\alpha\over\pi} L$ in $e^+(p_2)\;e^-(p_1)\rightarrow \bar{f}(p_4)\;f(p_3)$. Here, we use an obvious notation where the respective big log is $L = \ln(s/m_e^2)$ when $s=(p_1+p_2)^2$ is the center-of-mass energy squared. In Ref.~\cite{gribv-lptv:1972} it is also shown that the term $\frac{3}{2}Q_e^2{\alpha\over\pi} L$ exponentiates -- see also Refs.~\cite{frixione-2019,bertone-2019,frixione-2021,bertone-2022} for recent developments in the
attendant collinear factorization approach.  Three of us (SJ, BFLW, ZAW) have shown~\cite{Jadach:2023cl1} that the YFS theory allows an extension that would also exponentiate the latter term.\par
More precisely, in the s-channel the virtual infrared function $B$ can be extended~\cite{Jadach:2023cl1} to
\begin{equation}
\begin{split}
B_{CL}&\equiv B+{\bf \Delta B}\\
          &= \int {d^4k\over k^2} {i\over (2\pi)^3} 
                       \bigg[\bigg( {2p-k \over 2kp-k^2} - {2q+k \over 2kq+k^2} \bigg)^2{\bf -\frac{4pk-4qk}{(2pk-k^2)(2qk+k^2)}}\bigg],
\end{split}
\end{equation}
while the real infrared function $\tilde{B}$ can be extended~\cite{Jadach:2023cl1} to 
\begin{equation}
\begin{split}
\tilde{B}_{CL} &\equiv \tilde{B}+{\bf \Delta\tilde{B}}\\
 &=\frac{-1}{8\pi^2}\int\frac{d^3k}{k_0}\bigg\{\large(\frac{p_1}{kp_1} - \frac{p_2}{kp_2}\large)^2 +{\bf \frac{1}{kp_1}\large(2 -\frac{kp_2}{p_1p_2}\large)}\\
                                          &\qquad\qquad+{\bf \frac{1}{kp_2}\large(2 -\frac{kp_1}{p_1p_2}\large)}\bigg\},
\end{split}
\label{eq-real2}
\end{equation}
where the extensions are indicated in boldface in an obvious notation~\footnote{See Ref.~\cite{Jadach-unpublhd-2002} for integrated form of BCL.}. The YFS infrared algebra is unaffected by these extensions while the $B_{CL}$ does exponentiate the entire $\frac{3}{2}Q_e^2{\alpha\over\pi} L$ term and the $\tilde{B}_{CL}$ does carry the respective collinear big log of the exact result in Ref.~\cite{berends-neerver-burgers:1988} in the soft regime.\par 
The corresponding collinear extension of the soft eikonal amplitude factor for CEEX defined in Ref.~\cite{ceex2:1999sh}
for the photon polarization $\sigma$ and $e^-$  helicity $\sigma'$ is given by 
\begin{equation}
\begin{split}
\sfac_{CL,\sigma}(k) = \sqrt{2}Q_ee\bigg[-\sqrt{\frac{p_1\zeta}{k\zeta}}\frac{<k\sigma|\hat{p}_1 -\sigma>}{2p_1k}
    +{\bf \delta_{\sigma'\;-\sigma}\sqrt{\frac{k\zeta}{p_1\zeta}}\frac{<k\sigma|\hat{p}_1 \sigma'>}{2p_1k}}\\
    + \sqrt{\frac{p_2\zeta}{k\zeta}}\frac{<k\sigma|\hat{p}_2 -\sigma>}{2p_2k}+{\bf \delta_{\sigma' \sigma}\sqrt{\frac{k\zeta}{p_2\zeta}}\frac{<\hat{p}_2 \sigma'|k -\sigma>}{2p_2k}}\bigg],
\end{split}
\label{eq-real4}
\end{equation}
where from Ref.~\cite{ceex2:1999sh} $\zeta\equiv (1,1,0,0)$ for our choice for the respective auxiliary vector in our Global Positioning of Spin (GPS)~\cite{gps:1998} spinor conventions with the attendant definition $\hat{p}= p - \zeta m^2/(2\zeta p)$
for any four vector $p$ with $p^2 = m^2.$ We again use boldface to denote the collinear extension terms. 
Upon taking the modulus squared of $\sfac_{CL,\sigma}(k)$ we see that the extra
non-IR divergent contributions reproduce the known collinear big
log contribution which is missed by the usual YFS algebra.
\par
\begin{figure}[h!]
\begin{center}
\setlength{\unitlength}{1in}
\begin{picture}(6,2.0)(0,0)
\put(0.55,0){\includegraphics[width=4.7in]{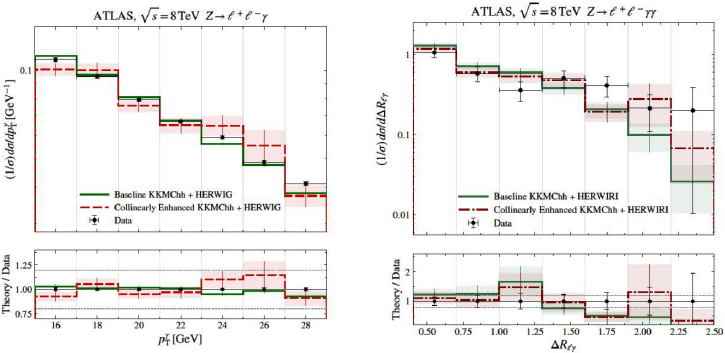}}
\end{picture}
\end{center}
\vspace{-5mm}
\caption{Comparison of the ATLAS data on $Z/\gamma$ production at $8$ TeV with the collinearly enhanced (red dashed curves) and non-enhanced (green solid curves) versions of KKMChh for the $p^\gamma_T$ and $R_{\ell\gamma}$ observables as defined in Ref.~\cite{atlas-epjc-zg:2024}.}
\label{fig1}
\end{figure}

In Refs.~\cite{kkmchh1312:2026,roy-disst:2026} we have implemented the YFS collinear improvement of KKMChh in version 1.312. We illustrate the effects
of the collinear improvement in Fig.~\ref{fig1} in comparison to the ATLAS data on $Z \rightarrow \ell^+\ell^-\gamma$ and $Z \rightarrow \ell^+\ell^-\gamma\gamma$
at 8 TeV from Ref.~\cite{atlas-epjc-zg:2024}. 
Higher statistics comparisons expected at
HL-LHC would presumably allow a definitive check on the collinear enhancement improvement in the respective precision. The latter would be important for
the physics program of the FCC.\par
\section{Summary}
The amplitude-based resummation allows improved control of the infrared (IR) and collinear (CL) limits in renormalizable relativistic quantum field theory.
MC realizations of such resummation are needed for current and future precision collider physics scenarios as envisioned for HL-LHC, FCCee, LCF, CEPC, FCChh, SPPC,
SSC-RESTART, and the more speculative 10 TeV muon collider~\cite{skoIPAC:2022}. New, collinearly enhanced soft functions imply a higher level of accuracy for
a given level of exactness in the IR-finite YFS hard photon residuals. This leads to an enhanced toolbox available to extend the (CEEX) YFS MC method to
the important processes at present and future colliders. Some New Physics may hang in the balance at LHC, FCC, and
other future colliders! \par
\section*{Acknowledgments}
Two of us (BFLW and ZAW)  thank Prof. U. Wiedemann for the support and kind hospitality of the CERN TH Department.
S.A. Yost was supported in part by a grant from the Citadel Foundation. \par
\bibliography{Tauola_interface_design}{}
\bibliographystyle{utphys_spires}

\end{document}